# Spatiotemporal Reconstruction of Transient Temperature Fields during Nanosecond Laser-Induced Damage in KDP Crystals Using Sparse Temporal Data

Hao Yang[1,2,*], Jian Cheng[1], Qi Liu[1], Linjie Zhao[1], Wenyu Ding[1], Chao Tan[1], Kai Cheng[2], and Mingjun Chen[1]

[1]State Key Laboratory of Robotics and System, Harbin Institute of Technology, Harbin 150001, China

[2]Department of Mechanical and Aerospace Engineering, Brunel University London, Uxbridge UB8 3PH, United Kingdom

*Corresponding author. E-mail addresses: hao.yang.res@outlook.com and Hao.Yang@brunel.ac.uk

## Abstract:

During nanosecond laser irradiation of KDP (potassium dihydrogen phosphate) crystals, rapid energy deposition leads to localized temperature increases and subsequent thermal relaxation. Understanding the spatiotemporal evolution of the transient temperature field is important for investigating laser-induced damage. However, dense temporal sampling requires substantial computational and experimental resources. This study investigates the reconstruction of transient temperature fields using sparse temporal data. Two-dimensional temperature fields obtained from finite element method (FEM) simulations were used to construct a dataset containing temperature fields at known time points. A multilayer perceptron (MLP) was trained to map spatial coordinates and time to temperature. Linear interpolation (Linear) and piecewise cubic Hermite interpolating polynomial (PCHIP) were used as benchmark methods. The results show that extended training improves MLP reconstruction accuracy. All methods capture the main spatial temperature distribution and its overall temporal evolution, but their accuracy in the hotspot region depends on the physical stage. PCHIP performs better during the early and intermediate stages of laser irradiation and the thermal relaxation stage, whereas MLP671 achieves higher local reconstruction accuracy during late irradiation and the early post-irradiation stage. For peak temperature prediction, MLP671 achieves a relative error of approximately 5.01% at the time of the maximum temperature, outperforming the other methods. Linear and PCHIP provide more accurate peak location predictions across most test time points. These findings demonstrate the potential of sparse temporal data for reconstructing transient temperature fields during nanosecond laser-induced damage in KDP crystals.

# 1. Introduction

High-power laser systems play a crucial role in research on high-energy-density physics and the development of advanced laser technologies [1,2]. Potassium dihydrogen phosphate (KDP) crystals are widely used in high-power laser systems for critical functions such as frequency conversion and electro-optic modulation, owing to their broad optical transmission range, high nonlinear optical conversion efficiency, and suitability for growth into large-sized crystals [3,4]. However, as the output energy and power density of laser systems continue to increase, laser-induced damage in KDP crystals has become an important factor limiting the performance of optical components and the stable operation of these systems [4-8]. Under nanosecond laser irradiation, laser energy is rapidly deposited in localized regions, causing a sharp temperature rise and substantial spatial temperature gradients [5,9-11]. Even after the laser irradiation ceases, the temperature field continues to evolve through processes of heat conduction and thermal relaxation [10-12]. Consequently, accurately characterizing the spatial distribution and temporal evolution of the transient temperature field is essential for understanding laser-induced damage in KDP crystals [5,9,13].

Numerical simulations of thermal effects during laser-induced damage have addressed several aspects, including temperature-dependent absorption, heat conduction, and multi-physics coupling. Carr *et al*. [10] used numerical simulations to investigate the formation and propagation of solid-state absorption fronts in fused silica under intense laser irradiation, revealing the interactions among temperature-activated absorption, free-electron transport, and thermal diffusion. Duchateau *et al*. [11] developed a model coupling temperature-dependent absorption and heat transfer to investigate laser-induced damage in transparent optical materials, including KDP crystals. Yang *et al*. [5,9] established a model coupling the electromagnetic field, thermodynamics, and hydrodynamics (CETH model), to analyze nanosecond laser-induced damage triggered by manufacturing defects. The model describes laser energy deposition, temperature field distribution, and the dynamic response of the material. Subsequent studies have continued to explore thermal effects and multiscale interactions during laser-induced damage in optical components [12,14]. For experimental diagnostics, time-resolved spectroscopic thermometry and time-resolved pump-probe imaging have been used to investigate the transient behavior of laser-induced damage. Carr *et al*. [15] measured broadband radiation generated during the damage process using time-resolved spectroscopy and fitted the measured spectra to a Planck blackbody radiation model to determine the local transient temperature in damaged regions of DKDP crystals. Demos *et al*. [16-18] utilized time-resolved microscopic imaging to observe dynamic processes such as plasma formation, material ejection, crack propagation, and subsequent cooling. Similar imaging techniques have also been used to investigate multifocal and filamentary damage, as well as their spatiotemporal evolution in transparent optical components [19-22]. Stress imaging has also been used to investigate shock wave propagation, stress wave evolution, and crack growth during laser-induced damage [23]. Focusing on bulk and surface damage in KDP crystals, Zhu *et al*. [24] investigated the dynamic evolution of bulk damage and stress waves, while Yang *et al*. [5,9] and Wang *et al*. [25] observed damage initiation triggered by surface defects, as well as the formation of damage pits and shock wave propagation. In addition to experimental measurements and numerical simulations, reconstructing complete physical fields from limited observational data has attracted increasing attention in thermal science and computational research. Among traditional methods, linear interpolation (Linear) and piecewise cubic Hermite interpolating polynomial (PCHIP) can be used to estimate temperature fields at intermediate time points from temperature fields at known time points [26]. PCHIP constructs locally monotonic piecewise cubic polynomials, providing smooth interpolation while preserving the local shape characteristics of the data [27,28]. With the development of machine learning, neural networks have increasingly been used to reconstruct physical fields from sparse observations. Wang *et al*. [29] proposed a neural network approach incorporating analytical solutions to reconstruct three-dimensional temperature fields from sparse observational data. Zhao *et al*. [30] and Huang *et al*. [31] used Fourier

Neural Operators and their tensorized variants to reconstruct flow and thermal fields from sparse observations. Recent studies have also explored continuous spatiotemporal field representations and the incorporation of physical priors [32,33].

Existing studies have used numerical simulations and experimental diagnostics to investigate local thermal effects and the dynamic evolution of laser-induced damage in KDP crystals under nanosecond laser irradiation [5, 9, 15, 24]. However, numerical simulations with dense temporal sampling impose substantial demands on computational resources, data output, and storage. Experimental diagnostics are also constrained by measurement principles and spatiotemporal resolution, making it difficult to directly capture complete transient temperature fields. Although recent studies have explored the reconstruction of temperature and other physical fields from sparse observations [29-33], they have primarily focused on spatially sparse observations or other forms of discrete data. However, limited attention has been paid to reconstructing transient temperature fields in KDP crystals during nanosecond laser-induced damage, where spatial temperature distributions are available at specific time points but temporal sampling is sparse. Therefore, it is essential to develop methods for reconstructing transient temperature fields from sparsely sampled temporal data and to systematically evaluate the performance of various approaches across different physical stages and temperature field features. Such methods would improve the use of limited simulation and experimental data while reducing the need for dense temporal sampling.

In this paper, we investigate the reconstruction of transient temperature fields during the nanosecond laser-induced damage of KDP crystals using sparsely sampled temporal data. First, we establish a spatiotemporal reconstruction model based on a multilayer perceptron (MLP), which utilizes temperature field data from a limited number of known time points to reconstruct the transient temperature field throughout the damage process. We then compare this approach with traditional temporal interpolation methods to analyze their respective performance in temperature field reconstruction. Furthermore, we evaluate the reconstruction performance across different physical stages, considering the overall temperature field, hotspot regions, and peak temperature characteristics, to assess the applicability of different methods. This study establishes a framework for reconstructing transient temperature fields from sparsely sampled temporal data. It clarifies the performance and applicability of different reconstruction methods for nanosecond laser-induced damage in KDP crystals. This work provides a new methodology and a foundational basis for reconstructing transient temperature fields, analyzing thermal effects, and evaluating damage behavior in KDP crystals and other transparent optical components subjected to laser irradiation.

## 2. Model and Theory

Under nanosecond laser irradiation, laser energy is rapidly deposited around surface defects in KDP crystals, resulting in localized heating and ultimately inducing surface damage. The overall physical process and the corresponding numerical model are illustrated in Fig. 1. Figure 1(a) illustrates the localized damage process near surface defects in a KDP crystal under laser irradiation. Intense laser exposure can induce localized melting, vaporization, and molten material ejection, accompanied by shock wave propagation. Based on the physical processes of laser-induced damage, a CETH model was developed [9], as shown in Fig. 1(b). This model accounts for the incident laser, as well as the vapor, molten, and solid-state KDP regions. The model provides temperature field distributions at different time points, which are used to construct the spatiotemporal dataset and train the temperature field reconstruction model.

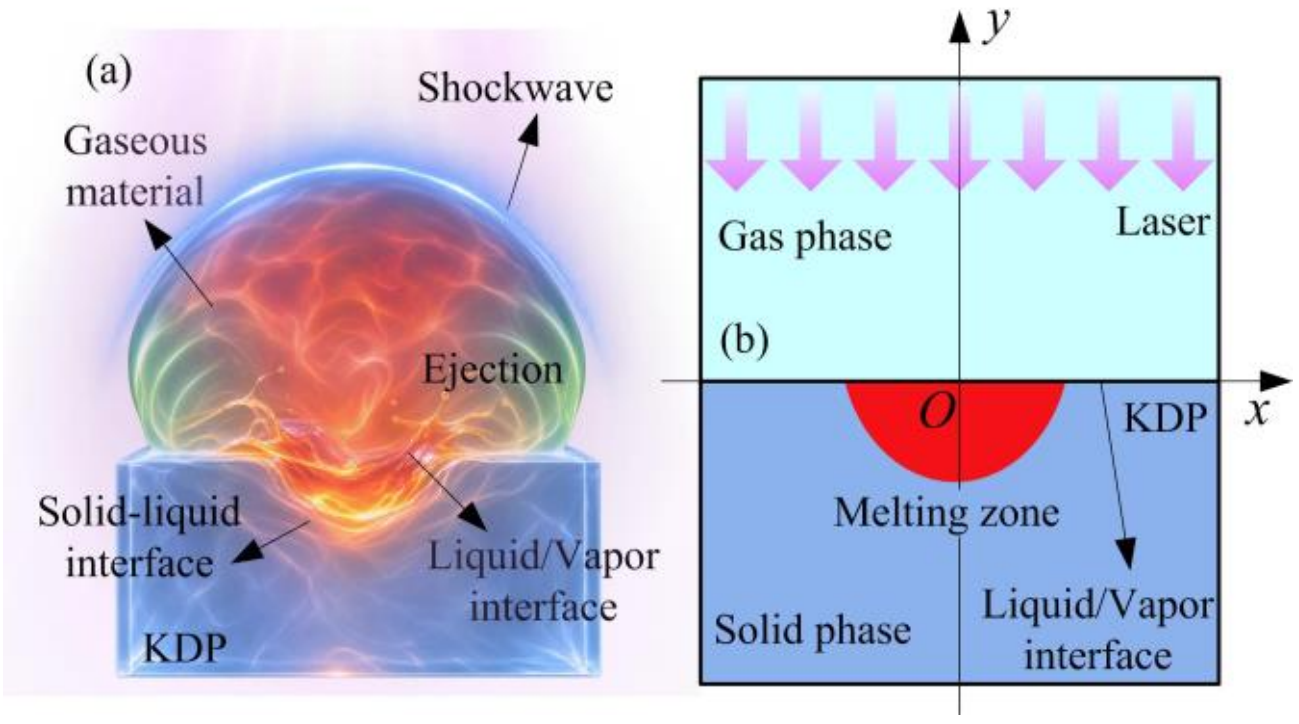

FIG. 1 Schematic of the physical processes and numerical model of laser-induced damage in KDP crystals. (a) Schematic of the localized damage process near surface defects in a KDP crystal under laser irradiation, including melting, vaporization, molten material ejection, and shock wave propagation. (b) Numerical model of the laser-induced damage region, showing the incident laser as well as the vapor, molten, and solid KDP regions.

Figure 2 illustrates the construction of the transient temperature field dataset based on FEM simulations and the corresponding sampling strategy. A total of 200 transient temperature fields were obtained from CETH-based FEM simulations [9], with a spatial resolution of $512 \times 512$ and a time interval of 100 ps over the range of 0.1-20 ns. A hybrid spatial sampling strategy was employed, combining sparse sampling across the global grid with high-density sampling in localized hotspot regions. Among the 26 selected time points, 22 were used for training and 4 for validation. The remaining 172 unobserved time points were used for independent testing, while 2 additional time points were excluded from the analysis. The bottom-right section also shows the three physical stages of the process, with 0-3 ns corresponding to the laser irradiation stage, 3-5 ns to the early post-irradiation stage, and 5-20 ns to the thermal relaxation stage.

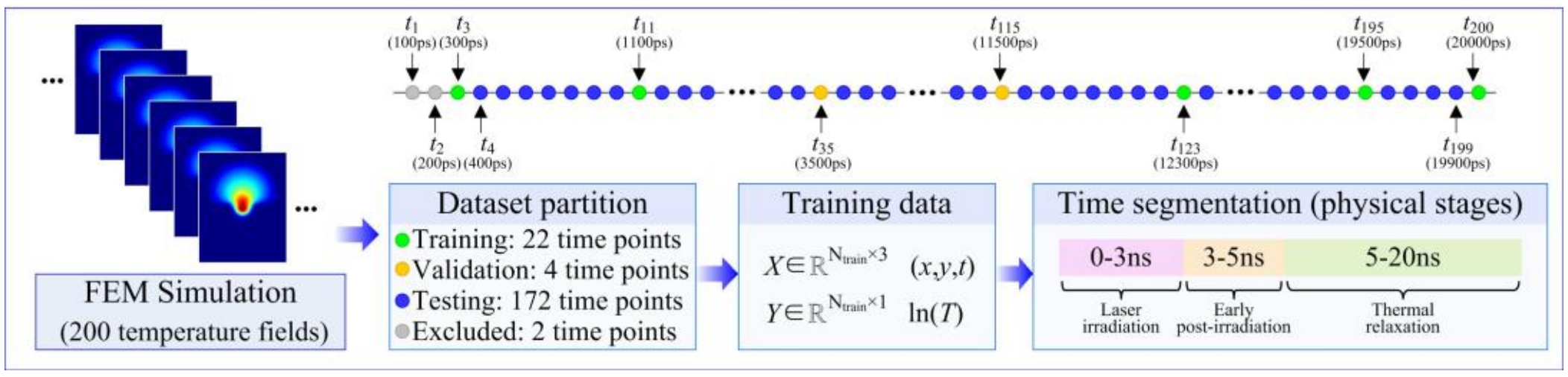

FIG. 2 Construction of the transient temperature field dataset based on FEM simulations and the corresponding sampling strategy.

The MLP architecture for spatiotemporal temperature field reconstruction is illustrated in Fig. 3. The model takes the normalized spatial coordinates $(x, y)$ and time variable $t$ as inputs and consists of a fully connected neural network with three hidden layers, configured as 3-64-64-64-1. The Tanh activation function is applied within the hidden layers, and the output is the predicted logarithm of temperature $\ln(T)$ [34, 35]. By learning the nonlinear mapping from spatiotemporal coordinates to $\ln(T)$, the model enables point-wise temperature prediction at arbitrary spatiotemporal coordinates. The two-dimensional temperature field at a given time is then reconstructed by applying an exponential transformation to the predicted values and mapping them onto the spatial grid.

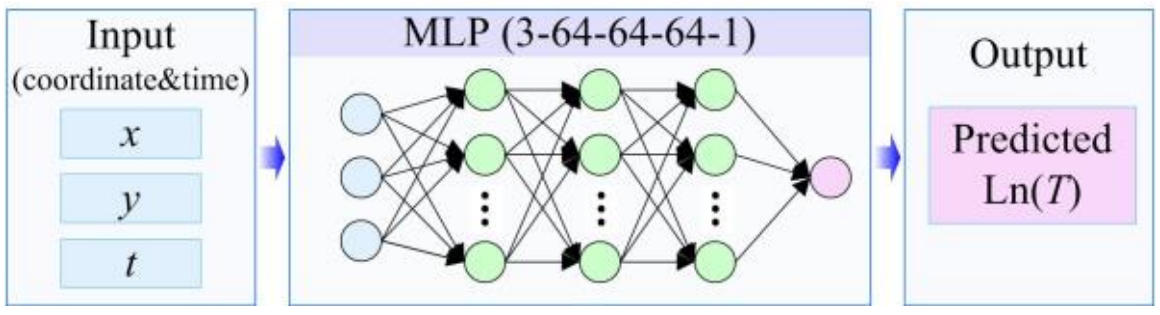

FIG. 3 MLP architecture for spatiotemporal temperature field reconstruction.

Figure 4 shows the evolution of the training and validation losses over the training epochs. A logarithmic scale is used for the vertical axis to better display the variation in loss values across different stages of training. The green dashed line marks the optimal model checkpoint selected based on the validation loss, corresponding to epoch 671, where the validation loss reaches its minimum of $2.62 \times 10^{-4}$.

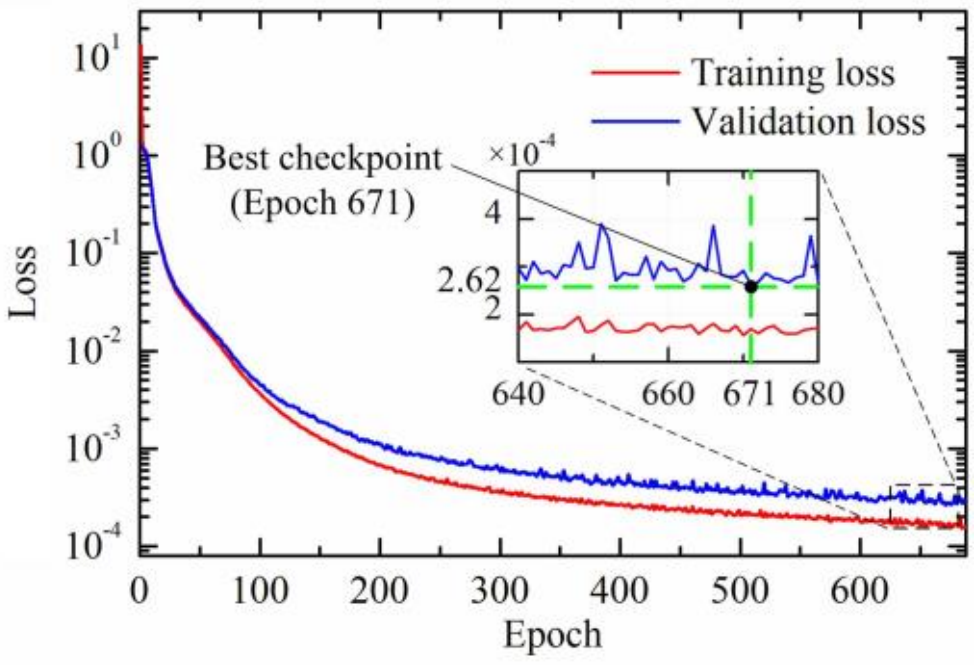

FIG. 4 Training and validation loss curves of the MLP model.

To evaluate the performance of the MLP-based spatiotemporal temperature field reconstruction method, Linear and PCHIP were selected as traditional benchmark methods [26-28]. Both methods estimate temperature fields at unobserved time points based on temperature fields at known time points. The results are then compared with those obtained using the MLP-based method to evaluate the performance of the different approaches in reconstructing temperature fields at unobserved time points.

Mean absolute error (MAE) was used to quantify the accuracy of temperature field reconstruction. The full-field MAE was calculated over the entire computational domain as:

$$MAE_{\text{full}}(t) = \frac{1}{N} \sum_{i=1}^{N} \left| \hat{T}_i(t) - T_i(t) \right| \tag{1}$$

where $T_i(t)$ and $\hat{T}_i(t)$ denote the reference and reconstructed temperatures at the $i$ grid point at time t, respectively, and N is the total number of grid points.

To evaluate reconstruction accuracy in the hotspot region, the MAE within the region of interest (ROI) was calculated as follows:

$$MAE_{\mathrm{ROI}}(t) = \frac{1}{N_{\mathrm{ROI}}} \sum_{i \in R} \left| \hat{T}_i(t) - T_i(t) \right| \tag{2}$$

where $R$ denotes the region of interest and $N_{\mathrm{ROI}}$ represents the total number of grid points within this region.

# 3. Results and discussion

## 3.1 Overall reconstruction performance

To evaluate the performance of different methods in reconstructing transient temperature fields in KDP crystals, we compared two representative MLP models trained for different numbers of epochs with two traditional temporal interpolation methods. Specifically, MLP300 denotes the MLP model trained for 300 epochs, whereas MLP671 denotes the model trained for 671 epochs, which achieved the lowest validation loss. The traditional benchmark methods were Linear and PCHIP. All methods were evaluated against reference temperature fields obtained from FEM simulations, with comparisons performed at the same time points.

Figure 5 shows the two-dimensional temperature field distributions obtained using the different methods at three representative time points with 1.5, 3, and 10 ns. These time points represent the temperature field during laser irradiation, toward the end of irradiation, and during the subsequent thermal relaxation stage, respectively. At 1.5 ns, the temperature field exhibits a distinct hotspot region, primarily near the laser interaction zone. At 3 ns, the hotspot region evolves further as heat accumulates during continued laser irradiation, accompanied by changes in its spatial distribution. These localized thermal effects and their evolution are consistent with previous studies on temperature fields and material responses during defect-induced damage in KDP crystals [5,9]. At 10 ns, laser irradiation has ceased and the temperature field has entered the thermal relaxation stage. The temperature distribution around the hotspot region exhibits a different spatial pattern from that during laser irradiation. This evolution is consistent with previous studies on heat conduction and temperature field evolution during laser-induced damage [10-12]. Overall, MLP300, MLP671, Linear, and PCHIP all reproduce the main spatial features of the FEM reference temperature fields. Although differences exist in the predicted temperature values, the reconstructed fields remain consistent with the FEM reference fields in their overall spatial patterns. These results indicate that different methods can reproduce the overall spatial distribution of temperature fields at unobserved time points using data from a limited number of known time points.

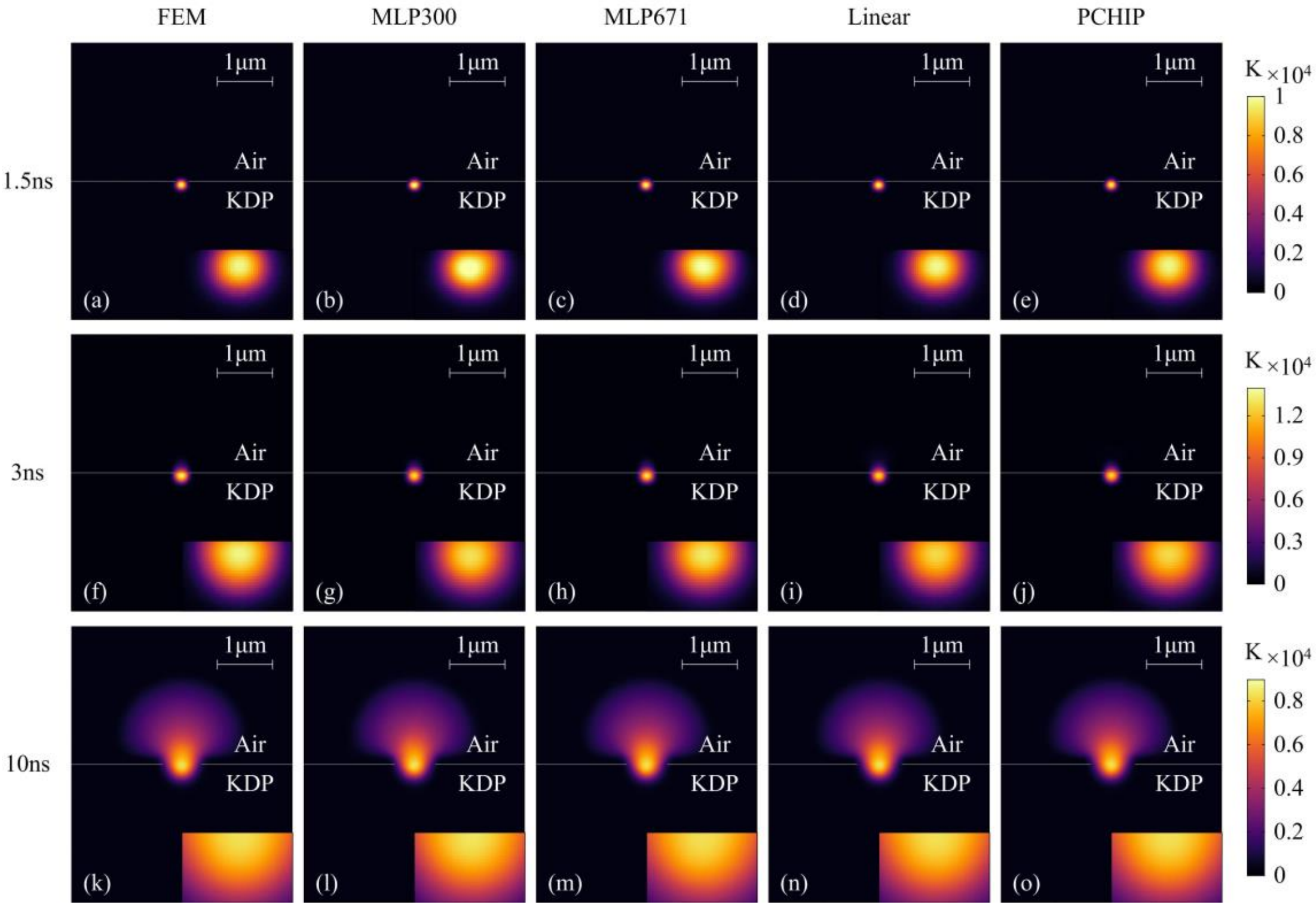

FIG. 5 Comparison of temperature fields obtained from FEM simulations and different reconstruction methods. From left to right, the columns show the temperature fields from the FEM simulation, MLP300, MLP671, Linear, and PCHIP. The rows, from top to bottom, correspond to 1.5 ns, 3 ns, and 10 ns, respectively. Each panel shows the temperature distribution in the KDP crystal within and around the laser-affected region, with the color bar on the right indicating the temperature magnitude.

To further evaluate the reconstruction accuracy of different methods across the entire temperature field, Figure 6 shows the full-field MAE of the four methods at the independent test time points. The four methods exhibit distinct temporal variations in full-field reconstruction error. MLP300 exhibits relatively high full-field errors, with a pronounced increase during the later stage of laser irradiation and comparatively high errors persisting into the thermal relaxation stage. In contrast, MLP671 generally exhibits lower errors than MLP300, indicating that extended training improves the full-field reconstruction accuracy of the MLP model. Linear and PCHIP exhibit different temporal error patterns. Linear shows several pronounced error peaks between approximately 3 and 8 ns, with full-field MAE values at certain time points substantially exceeding those of the other methods. This suggests that Linear has difficulty capturing the temporal evolution of the temperature field during certain transient stages. PCHIP also exhibits local error fluctuations during this period, but its peak errors remain lower than those of Linear. As time progresses, the errors of both Linear and PCHIP decrease substantially and remain relatively low during most of the later stages. Overall, MLP671 outperforms MLP300 in full-field reconstruction, whereas Linear and PCHIP exhibit more pronounced stage-dependent variations in their errors. In particular, the full-field errors of traditional interpolation methods are relatively high during the early stages of transient evolution but decrease substantially during the later stages. These results indicate that full-field reconstruction performance is time-dependent. Therefore, the applicability of different methods cannot be determined solely from the error at a single time point or the average error across the entire test set, but requires consideration of error variations across different temporal stages.

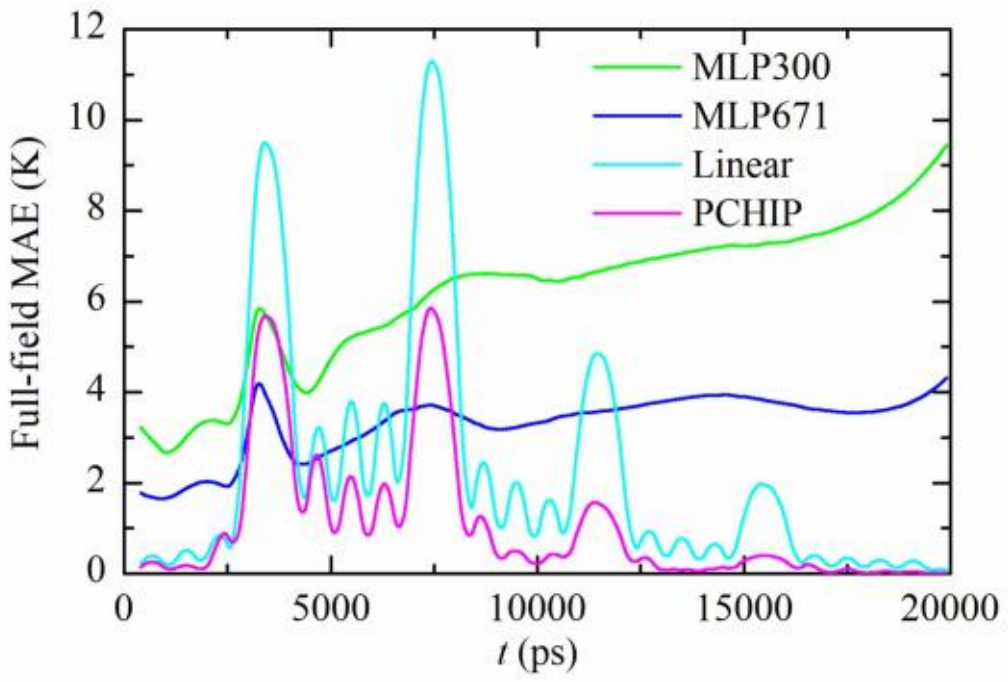

FIG. 6 Full-field MAE for different reconstruction methods as a function of time.

## 3.2 Reconstruction of hotspot regions

Although the reconstruction methods show good agreement in reproducing the overall spatial distribution of the temperature field, the hotspot region near the laser interaction zone is characterized by higher temperatures and steeper spatial temperature gradients. Accurate reconstruction of this region is important for characterizing the local thermal response [5,9,15]. Therefore, an enlarged view of the hotspot region is examined to evaluate how well the different methods reproduce its temperature distribution and spatial gradients.

Figures 7(a)-(e) show the local temperature distributions within the hotspot region at $t$ = 3 ns, obtained from FEM simulations and the four reconstruction methods. MLP300, MLP671, Linear, and PCHIP all reproduce the main spatial features of the hotspot region, with the hotspot center and surrounding temperature distributions generally consistent with the FEM reference results. To further examine the spatial distribution of reconstruction errors, Fig. 7(f)-(i) show the temperature error maps for each method relative to the FEM reference results. The error patterns within the hotspot region differ among the methods, indicating that although they reproduce similar overall spatial features, their local temperature predictions are not identical. To quantitatively evaluate the reconstruction accuracy within the hotspot region, the ROI at each time point was defined based on a relative temperature rise threshold of 10%, using the corresponding FEM reference temperature field as the baseline. The ROI MAE for each method within this region is shown in Fig. 7(j). MLP671 achieves the lowest ROI MAE of 292.58 K, followed by PCHIP (345.99 K), MLP300 (366.88 K), and Linear (413.60 K). Compared with MLP300, MLP671 reduces the ROI MAE by approximately 20.25%, indicating that extended training improves the MLP model’s accuracy in reconstructing local temperature distributions within the hotspot region. Among the four methods, MLP671 achieves the lowest ROI MAE at 3 ns. To further examine how well each method reproduces the spatial variations in hotspot temperature, horizontal temperature profiles passing through the hotspot center were extracted, and the corresponding results are presented in Fig. 7(k). While all methods capture the high temperatures near the hotspot center and the gradual temperature decay toward the periphery, some deviations remain near the peak and in regions with steep temperature gradients. The predicted temperature profile of MLP671 closely follows the FEM reference curve, whereas MLP300 exhibits a more pronounced underestimation of the peak temperature. Linear and PCHIP predict lower peak temperatures than the FEM reference, although they still reproduce the main features of the high-temperature distribution near the hotspot

center. In the regions surrounding the hotspot, all methods reproduce the gradual temperature decay from the center outward, although some discrepancies remain in the local profiles. Figure 7(l) shows the corresponding temperature error profiles, in which the error is defined as the predicted temperature minus the FEM reference temperature. The temperature errors vary spatially, with notable deviations near the hotspot center and in regions with steep temperature gradients. Away from the hotspot region, the temperature errors of all methods are close to zero, whereas within the hotspot region, the error curves are predominantly negative. Specifically, MLP300 exhibits a pronounced negative error trough to the right of the hotspot center, with substantial spatial variations in error around the hotspot region and a maximum underestimation of approximately 1190 K. For MLP671, the error is relatively small at the hotspot center but increases in the surrounding regions, with a maximum absolute error of approximately 800 K. Linear and PCHIP exhibit broad regions of negative error within the hotspot region, with relatively gradual spatial variations in error. Furthermore, Linear produces a distinct positive error near the edge of the hotspot, where the predicted temperature exceeds the FEM reference temperature. These results indicate that reconstruction errors within the hotspot region depend not only on temperature magnitude but also on the spatial distribution of the hotspot and the associated temperature gradients.

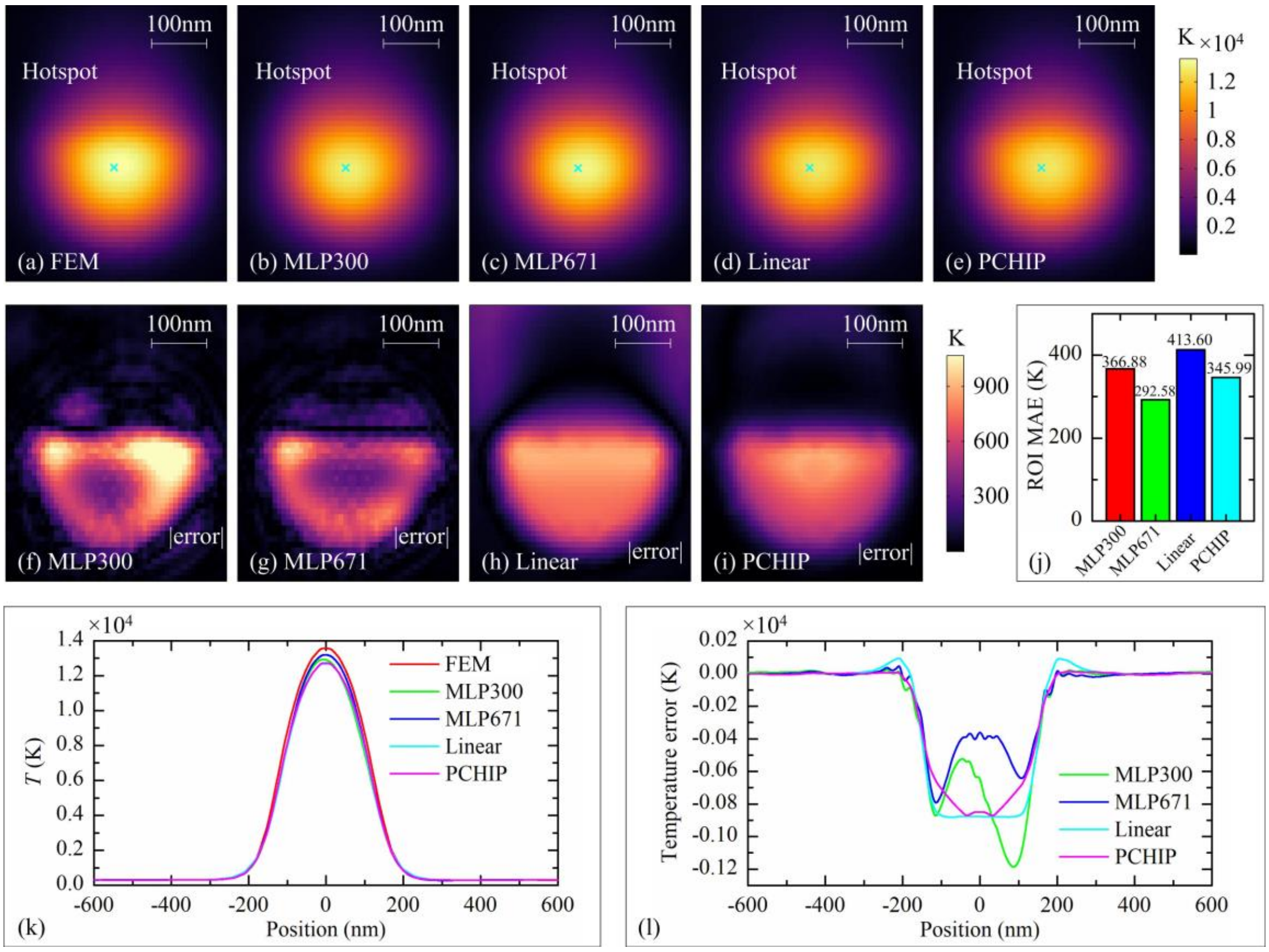

FIG. 7 Reconstruction results and error analysis of the local hotspot temperature field in a KDP crystal using different methods. (a)-(e) Temperature distributions within the hotspot region obtained from FEM simulations, MLP300, MLP671, Linear, and PCHIP, respectively. (f)-(i) Temperature error maps for the four reconstruction methods relative to the FEM reference. (j) ROI MAE of the four reconstruction methods within the hotspot region. (k) Horizontal temperature profile passing through the center of the hotspot region. (l) Corresponding horizontal temperature error profile.

Figure 8 shows the temporal variation in the ROI MAE for the four reconstruction methods. Unlike the full-field MAE shown in Fig. 6, the ROI MAE quantifies temperature deviations within the hotspot region, providing a more targeted assessment of each method’s ability to reconstruct localized high-temperature distributions and steep temperature gradients. As shown in Fig. 8, the ROI MAE of the four methods exhibits clear temporal variations. During the early and intermediate stages of laser irradiation, the ROI MAE of all four methods fluctuates around an overall increasing trend, with the errors ranked from lowest to highest as PCHIP, Linear, MLP671, and MLP300. During this stage, PCHIP yields the lowest ROI MAE, while MLP300 exhibits the highest. This suggests that PCHIP is more effective than Linear, MLP300, and MLP671 in capturing the temporal evolution of local temperatures during stages in which the temperature field evolves relatively continuously. During the late stage of laser irradiation, the ROI MAE of all four methods increases sharply, reaches a pronounced peak, and then decreases rapidly. At this point, the ranking of the methods changes markedly, with Linear producing the highest ROI MAE and MLP671 the lowest. PCHIP and MLP300 fall between them, with MLP300 exhibiting a lower ROI MAE than PCHIP. Notably, MLP671 exhibits a pronounced advantage during the period around the transient error peak. This advantage may be associated with the rapid evolution of the temperature field and the pronounced changes in local temperature distributions during this period. Traditional interpolation methods rely primarily on adjacent known time points to reconstruct temperature fields at intermediate time points. Consequently, when strongly nonlinear temporal variations occur between known time points, reconstruction errors can increase substantially [27,28]. In contrast, the MLP671 model uses both spatial coordinates and temporal information to establish a joint mapping, achieving lower ROI MAE than the other methods during this period. Upon entering the thermal relaxation stage, the ROI MAE of all four methods gradually stabilizes. The ranking of the methods in terms of ROI MAE, from lowest to highest, remains PCHIP, Linear, MLP671, and MLP300, consistent with that observed during the early and intermediate stages of laser irradiation. Among the four methods, PCHIP consistently yields the lowest ROI MAE, whereas both MLP models exhibit higher ROI MAE values. This is primarily because the temporal evolution of the temperature field becomes more gradual during the thermal relaxation stage. Traditional interpolation methods are well suited to capturing temperature variations between adjacent known time points, thereby achieving relatively high reconstruction accuracy. Considering the results across all three stages, PCHIP provides the lowest ROI MAE within the hotspot region during the early and intermediate stages of laser irradiation and the thermal relaxation stage. In contrast, MLP671 exhibits a lower ROI MAE during the transition from the late stage of laser irradiation to the early post-irradiation period, when the reconstruction errors change rapidly. Consequently, PCHIP is more suitable for hotspot reconstruction when the temperature field evolves relatively gradually, whereas MLP671 provides lower ROI MAE during transient periods characterized by rapid temperature field evolution.

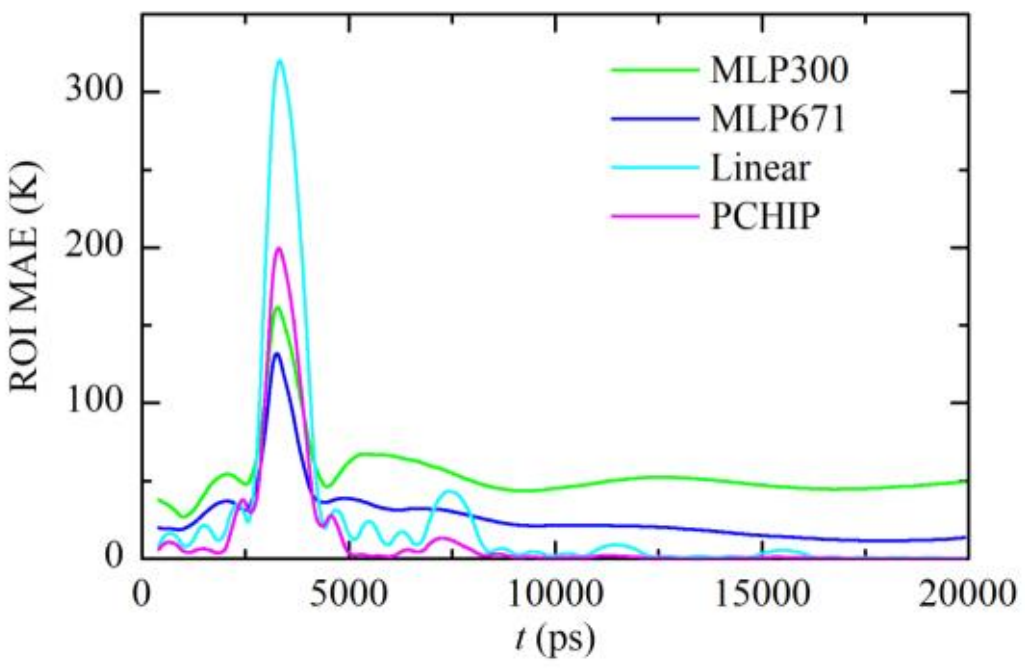

Fig. 8. ROI MAE within the hotspot region over time for different reconstruction methods.

### 3.3 Reconstruction of peak-temperature characteristics

To further evaluate the ability of different reconstruction methods to reproduce the maximum temperature, Fig. 9 compares the temporal evolution of the maximum temperature predicted by the four methods with the FEM reference results. During the laser irradiation stage, the maximum temperature initially changes slightly before rising rapidly. It reaches its peak at approximately 3-4 ns, shortly after the laser irradiation ends. Subsequently, the maximum temperature gradually decreases during the thermal relaxation stage. All four methods capture the overall trend and show good agreement with the FEM reference results over most of the time domain, indicating that they can reproduce the temporal evolution of the maximum temperature to some extent. However, the differences between the methods become more pronounced during the rapid temperature rise and around the temperature peak. MLP671 predicts the highest peak temperature and provides the closest agreement with the FEM reference, followed by MLP300. In contrast, Linear and PCHIP predict relatively lower peak temperatures. These results indicate that MLP671 provides a more accurate prediction of the maximum temperature near its peak, whereas Linear and PCHIP tend to underestimate the peak temperature during this period.

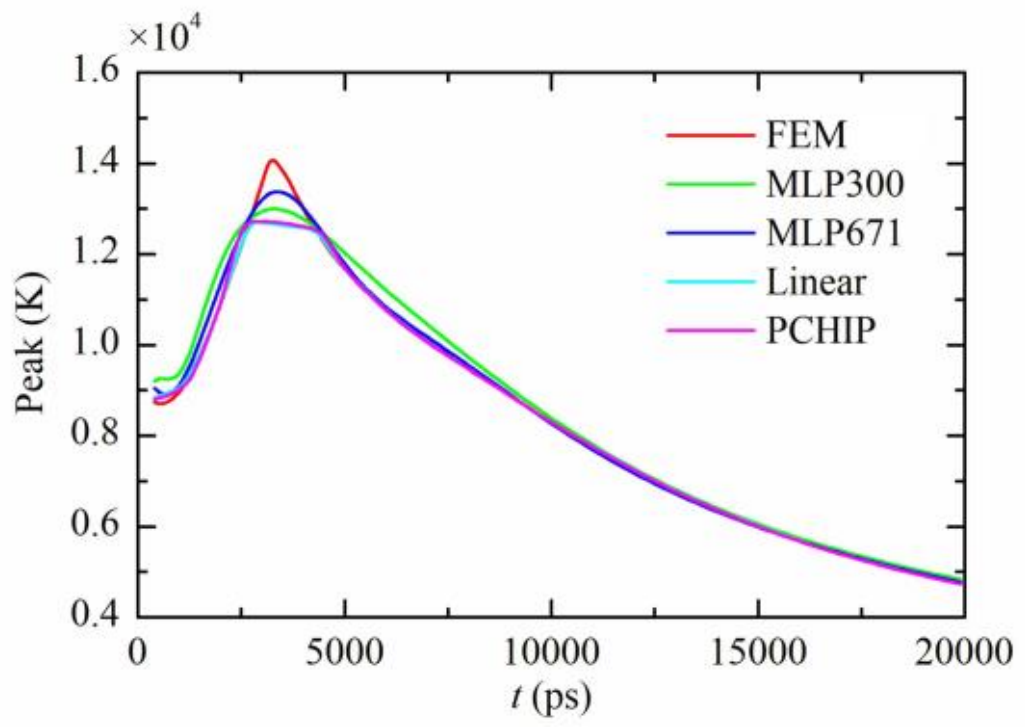

FIG. 9 Temporal evolution of the maximum temperature obtained using different reconstruction methods and FEM simulations.

Figure 10 illustrates the temporal evolution of the peak relative error and the peak location error. The peak relative error measures the deviation between the predicted maximum temperature and the FEM reference value, whereas the peak location error evaluates the accuracy of locating the maximum temperature within the temperature field. As shown in Fig. 10(a), the peak relative errors of all four methods exhibit clear temporal variations, with pronounced fluctuations between approximately 2 and 4 ns. This period spans the late laser irradiation stage and the early post-irradiation stage. Specifically, MLP300 exhibits substantial peak relative errors during the early laser irradiation stage and around the temperature peak. Although the error subsequently decreases, it continues to fluctuate during the later stages. In contrast, MLP671 generally exhibits lower peak relative errors than MLP300, particularly during the period of rapid temperature changes. Both Linear and PCHIP exhibit a pronounced error peak near 3.3 ns, followed by a rapid decline to relatively low levels for the remainder of the test period. Notably, at 3.3 ns, MLP671 achieves a peak relative error of 5.01%, lower than those of MLP300 (7.65%), Linear (10.06%), and PCHIP (9.75%). This indicates that MLP671 provides the most accurate prediction of the maximum temperature at this time point. Figure 10(b) presents the peak location errors of the four methods. Compared with the peak relative errors, the peak location errors exhibit more pronounced and irregular fluctuations. MLP300 exhibits pronounced deviations in peak location over several time intervals, with the peak location error reaching approximately 30 nm between 16 and 18 ns. Although MLP671 also exhibits fluctuations in peak location error, its maximum error remains relatively small. In contrast, the peak location errors of both Linear and PCHIP remain close to zero at most test time points. PCHIP exhibits only minor local deviations, suggesting that traditional interpolation methods are more effective in identifying the location of the maximum temperature.

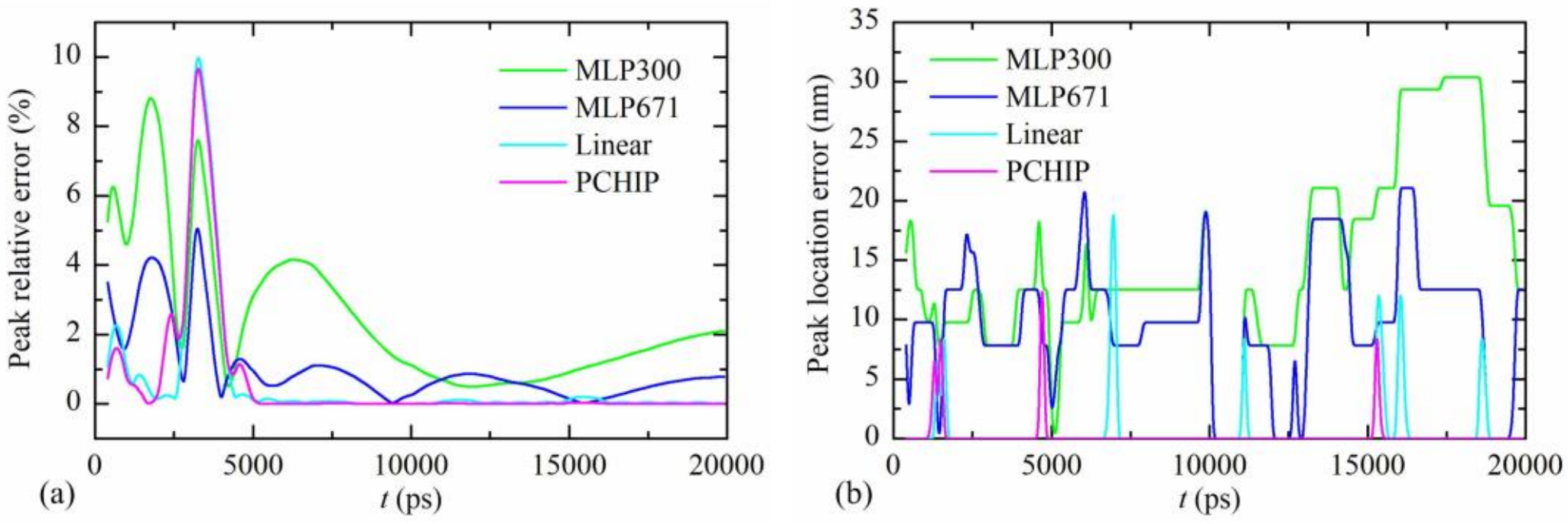

FIG. 10 Temporal evolution of the peak relative error and peak location error for different reconstruction methods. (a) Peak relative error. (b) Peak location error.

## 4. Conclusion

This study addresses the spatiotemporal reconstruction of transient temperature fields during nanosecond laser-induced damage in KDP crystals. Based on FEM simulation data, the reconstruction performance of an MLP is compared with that of traditional temporal interpolation methods across different physical stages. Using a dataset constructed through sparse temporal sampling, we systematically compare four methods, namely MLP300, MLP671, Linear, and PCHIP, based on full-field MAE, ROI MAE, peak relative error, and peak location error. The results indicate that extended training improves the reconstruction accuracy of the MLP. Both the MLP-based method and traditional interpolation methods can reproduce the main spatial features of the temperature field and its overall temporal evolution. Within the hotspot region, the reconstruction errors of all four methods exhibit pronounced temporal variations. PCHIP yields lower ROI MAE during the early and intermediate stages of laser irradiation and the subsequent thermal relaxation stage, whereas MLP671 achieves lower ROI MAE during the transition from the late laser irradiation stage to the early post-irradiation stage. Regarding peak temperature prediction, MLP671 achieves a peak relative error of approximately 5.01% at the time of the maximum temperature, lower than those of MLP300, Linear, and PCHIP, indicating its higher accuracy in predicting peak temperatures. Conversely, Linear and PCHIP exhibit lower peak location errors at most tested time points, suggesting that traditional interpolation methods hold an advantage in locating the maximum temperature. Therefore, the MLP-based spatiotemporal reconstruction approach and traditional temporal interpolation methods are complementary. In practical applications, MLP671 may be preferred when accurate prediction of peak temperature and local temperature distributions during rapidly evolving transient periods is required, whereas PCHIP is more suitable for reconstructing temperature fields during the early and intermediate stages of laser irradiation and the subsequent thermal relaxation stage. These findings highlight the distinct performance characteristics of the reconstruction methods in terms of full-field temperature distributions, hotspot regions, and peak temperature features. They provide a reference for selecting appropriate methods for transient temperature field reconstruction in KDP crystals and may inform future studies of other transparent optical materials subjected to laser irradiation.

## Acknowledgements

The author would like to express sincere gratitude to Dr. Hui Yang, Dr. Xiao Liang, Mr. Mohammed Hasan, Mr. Allan Santos, and other colleagues for their helpful discussions, encouragement, and support during the preparation of this manuscript.